 \documentclass[final,3p,times]{elsarticle}

\usepackage{amssymb}
\usepackage{amsmath}
\usepackage{color}
\usepackage{subfigure}
\usepackage{float}
\journal{Journal of Magnetism and Magnetic Materials}

\begin{document}
	
	\begin{frontmatter}
		
		
		
		\title{Monte Carlo simulations of skyrmion formation and stability in edge-engineered $\mathrm{NiI_2}$ nanoflakes}
		
		
		\author[a]{Yalım Cansın Karacan}
		\affiliation[a]{organization={The Graduate School of Natural and Applied Sciences, Dokuz Eylül University, Tr-35160, Izmir, Turkey}
			             }
		\author[]{Yusuf Y\"{u}ksel\corref{cor1}}
		\cortext[cor1]{Corresponding author}.
		\ead{yusuf.yuksel@deu.edu.tr}
		\address{Department of Physics, Dokuz Eyl\"{u}l University, Tr-35160 \.{I}zmir, Turkey}

		\begin{abstract}
We perform extensive Monte Carlo simulations to investigate the magnetic properties of $\mathrm{NiI_{2}}$ monolayers in a nanoflake geometry, extending the model by Amoroso et al. [Nature Communications 11 (2020) 5784]. The topology of the nanoparticle is tailored by introducing the Minkowski parameter $p$ which enables us to distinguish between various flake geometries including square, disk and diamond shapes, as well as by tuning the surface magnetic anisotropy acting on the outer spins. Stability of skyrmions and antibiskyrmions in temperature versus external field space is explored rigorously, and we find that the zero field antibiskyrmion and the field driven skyrmion
states maintain robust stability across different $p$ values. Strong surface anisotropy
produces a pinning effect that forces the boundary spins to align directly with the anisotropy axis. The external magnetic field preserves the thermal stability of the skyrmion state against surface induced perturbations, and the presence of surface anisotropy as well as edge
effects do not have any significant impact on the vortex size.  
\end{abstract}
		
		
		\begin{highlights}
			\item Edge engineering through the Minkowski parameter controls skyrmion confinement in $\mathrm{NiI_{2}}$ nanoflakes.
			\item Zero-field antibiskyrmions retain their stability across different geometries.	
			\item Field-induced skyrmions remain thermally robust against surface-induced perturbations.
		\end{highlights}
		
		
	\end{frontmatter}
	
		
		
\section{Introduction}\label{intro}
Following the discovery of graphene \cite{novoselov}, magnetism in two-dimensional (2D) materials has attracted significant theoretical and experimental interest \cite{burch2018magnetism}. 
Among the wide range of 2D materials exhibiting intrinsic magnetism, \(\text{CrI}_{3}\) stands out as the pioneering material that undergoes a ferromagnetic-to-paramagnetic phase transition. As resolved by magneto-optical Kerr effect (MOKE) microscopy, its monolayer form exhibits a well-defined Curie temperature of 45 K \cite{huang}, which is significantly lower than the value of 61 K observed in its bulk counterpart \cite{mcGuire}.
On the theoretical side, using some sophisticated techniques such as density functional theory (DFT) combined with Monte Carlo (MC) simulations, experimental Curie point reported for monolayer \(\text{CrI}_{3}\) has also been successfully verified in recent studies \cite{xue,webster2018curie,liu2021systematic,rzepkowski2023dmrg,wines2023systematic}.

In contrast to bulk materials, magnetism in 2D systems  cannot survive in the isotropic case due to thermal fluctuations, unless magnetocrystalline anisotropy stabilizes the magnetic order in monolayer limit \cite{mermin_wagner,gong2019two,gibertini2019magnetic}. In this regard, the pursuit of a new class of 2D materials exhibiting novel magnetic properties has become a major challenge from both technological and academic perspectives. In most magnetic materials, magnetic behavior is governed by symmetric spin exchange interactions whereas for a  distinct class of materials, broken inversion symmetry leads to an antisymmetric spin exchange interaction described by the Dzyaloshinskii–Moriya interaction (DMI) \cite{dzyaloshinsky1958thermodynamic,moriya1960anisotropic} which may result in non-collinear spin textures such as magnetic skyrmions \cite{skyrme1,skyrme2}. The first experimental evidence of a hexagonal skyrmion crystal was reported by Mühlbauer et al. \cite{muhlbauer} in the chiral magnet MnSi. Since then extensive theoretical and experimental efforts  have been directed toward thermal and room-temperature stability, electrical manipulation, and DMI tuning  \cite{du,li2023magnetic}. Moreover, skyrmion engineering offers great potential in bio-electronic applications, particularly in the development of skyrmion-based artificial synapses for neuromorphic computing \cite{huang00,song00,li00}. 

Theoretical first-principles calculations and MC simulations predict intrinsic ferromagnetism and strong DMI for a variety of materials, including $\mathrm{CrI_{3}}$ monolayer \cite{garbouj},  ruthenium halides \cite{huang2}, multiferroic heterobilayers \cite{dou}, and Janus monolayers of manganese dichalcogenides \cite{liang}. 
Furthermore, recent studies have shown that DMI strength and magnetic anisotropy can be significantly enhanced under the influence of tensile strain \cite{webster,shen,sun}.
By utilizing the exchange-bias effect, it has also been demonstrated that magnetic skyrmions can be stabilized at room temperature and zero external magnetic field \cite{rana, cheenikundil2024stability}. 
In addition to ferromagnetic systems, the exploration of topological spin textures has recently expanded toward geometrically frustrated antiferromagnets \cite{mohylna,rosales2015three}. 

While tuning the DMI  is a widely applied method for skyrmion formation, alternative  mechanisms are also viable; for instance, frustration induced by competing anisotropic exchange interactions can stabilize skyrmions in centrosymmetric systems such as $\mathrm{NiI_2}$, even in the absence of a magnetic field \cite{amoroso}. Kim et al. \cite{kim2026kitaev} experimentally demonstrated the presence of Kitaev interactions in $\mathrm{NiI_2}$ which stabilizes a higher-order SkX-2 crystal phase. On the other hand, Ma and coworkers \cite{ma2025spin} found that $\mathrm{NiI_2}$  exhibits a helimagnetic spin-spiral state in its monolayer form which is not the case in its bulk form. 

Within the  \(10 - 100 \text{ nm}\) scale, it may be possible to spatially confine skyrmions and also their  topological varieties \cite{mathur}. Besides, the potential use of magnetic nanoparticles in skyrmion-related applications promises the utilization of skyrmions as chiral bits in high-density data storage. Geometrical confinement of magnetic skyrmions and the high 
surface-to-volume ratio, as well as presence of physical boundaries may produce some profound effects on the formation and stability of magnetic skyrmions \cite{tyrpenou,diguet}.
To the best of our knowledge, studies addressing magnetic skyrmions in ultra-small nanoparticles remain remarkably scarce in the literature. Therefore, this work aims to systematically investigate how high surface-to-volume ratios and edge modifications induced by finite-size effects shape the magnetic properties of \(\text{NiI}_{2}\) nanodisks.

The remainder of this paper is organized as follows: In Sec. \ref{formulation}, we present our model and  details regarding the Monte Carlo simulations. Sec. \ref{results} is devoted to physical insights and discussions related to numerical findings extracted from simulations. Finally, Sec. \ref{conclude} summarizes our main findings and concluding remarks.









\section{Model and Formulation}\label{formulation}
In the present work, we consider a finite nanoflake of $\mathrm{NiI_{2}}$ where the geometric morphology of the nanoparticle is systematically controlled by utilizing the Minkowski distance formulation across the entire spin lattice
\begin{equation}\label{eq1}
	d_{p}(\mathrm{r}_{i})=\left(|x_{i}-x_{0}|^{p}+|y_{i}-y_{0}|^{p}\right)^{1/p}.
\end{equation}
In Eq. (\ref{eq1}), $p$ is the Minkowski parameter defining the outer shape of the nanoflake. The point $(x_{i},y_{i})$ represents the spatial position of the lattice site $i$,  and $(x_{0},y_{0})$ represents the midpoint coordinates of the particle. For the lattice sites belonging to the modeled nanoflake geometry, the following condition must be satisfied
\begin{equation}\label{eq2}
d_{p}(\mathrm{r}_{i})\leq R,
\end{equation}
where $R$ is defined as the characteristic length which corresponds to the half-width and radius for the square $(p\rightarrow\infty)$ and disk $(p=2.0)$ shaped particles, respectively. 	
As a morphological property, surface to total ratio of the simulated nanoflakes has been depicted as a function of the parameters $p$ and $R$ in Appendix (see Fig. \ref{fig_s1}). 	

The atomistic spin Hamiltonian defining the magnetic interactions considered in the model is given by
\begin{equation}\label{eq3}
\mathcal{H}=\frac{1}{2}\sum_{i\neq j}\mathbf{s}_{i}\mathbf{J}_{ij}\mathbf{s}_{j}-K_{s}\sum_{i\in surf.}\left(\hat{\mathbf{s}}_{i}.\mathbf{n}_{i}\right)^{2}-B_{z}\sum_{i}s_{i}^{z},
\end{equation}
where $\mathbf{s}_{i}$ is a classical spin vector with unit length, $\mathrm{J}_{ij}$ is a tensor containing the exchange coupling interactions, $K_{s}$ represents the magnetic anisotropy constant acting on the surface spins, and $B_{z}$ stands for the out-of-plane component of  the externally applied magnetic field.
We construct the total Hamiltonian of the $\mathrm{NiI_{2}}$ nanoflake by expanding the theoretical framework proposed by Amoroso et al. \cite{amoroso}. Since the $\mathrm{NiI_{2}}$ monolayer possesses an inversion center, the antisymmetric DM interaction vanishes. 
Therefore, the total exchange coupling tensor $\mathbf{J}_{ij}$ contains only the isotropic interactions and the two-site symmetric anisotropy.  We adopt the exact exchange parameters calculated for monolayer $\mathrm{NiI_{2}}$ \cite{amoroso}. The isotropic exchange constants up to the third nearest neighbors are $J_{1iso} = -7.0\text{ meV}$, $J_{2iso} = -0.3\text{ meV}$, and $J_{3iso} = +5.8\text{ meV}$. The two-site anisotropy components for the first nearest neighbors are $J_{xx} = -1.0\text{ meV}$, $J_{yy} = +1.4\text{ meV}$, $J_{zz} = -0.3\text{ meV}$, and $J_{yz} = -1.4\text{ meV}$. By integrating this exchange tensor with the surface magnetic anisotropy and the external magnetic field, the complete Hamiltonian takes the form defined by Eq. (\ref{eq3}). For details regarding the six interaction tensors, please refer to Appendix section and Ref. \cite{amoroso}.

In order to investigate the thermal and magnetic properties of the system, we employ Metropolis Monte Carlo simulation method with sequential spin update scheme \cite{binder,newman}. Random trial spins are generated using Marsaglia algorithm  \cite{marsaglia}. We impose free boundary conditions in each direction to mimic finite size effects. Starting from high-temperature spin configuration, the system is gradually cooled down to $T=0.01\text{ K}$ in small temperature steps. In order to calculate the physical properties, we consider $10^{5}$ Monte Carlo steps per site at each temperature after discarding the initial $25\%$ run for the thermalization. We perform 100 independent runs at each temperature to reduce statistical errors. During the simulation process we monitor the thermal variation of the following physical quantities;
\begin{itemize}
	\item Magnitude of the total magnetization
	\begin{equation}\label{eq4}
		M=\frac{1}{N}\left\lVert\sum_{i=1}^{N}\mathbf{s}_{i}\right\rVert,
	\end{equation} 
	\item Average internal energy per spin and heat capacity
	\begin{equation}\label{eq5}
		E=\frac{1}{N}\left\langle \mathcal{H}\right\rangle, \quad C=\frac{\partial\mathcal{H}}{\partial T},
	\end{equation}
	\item Skyrmion number
	\begin{equation}\label{eq6}
	\tanh\left(\frac{\Omega_{i}}{2}\right)=\frac{\mathbf{s}_{i}.(\mathbf{s}_{j}\times \mathbf{s}_{k})}{1+\mathbf{s}_{i}.\mathbf{s}_{j}+\mathbf{s}_{i}.\mathbf{s}_{k}+\mathbf{s}_{j}.\mathbf{s}_{k}}, \qquad Q=\frac{1}{4\pi}\sum_{i}\Omega_{i}	
	\end{equation}
	where $N$ is the total number of spins and $\Omega_{i}$ is calculated for each triangular plaquette \cite{dou} (see Fig. \ref{fig_s2} in Appendix). 
\end{itemize}

\section{Results and Discussion}\label{results}
\subsection{Stabilization of skyrmionic states in the absence of surface anisotropy}
\begin{figure}[htbp]
	\centering
	\subfigure[\hspace{0cm}]{\includegraphics[width=0.45\textwidth]{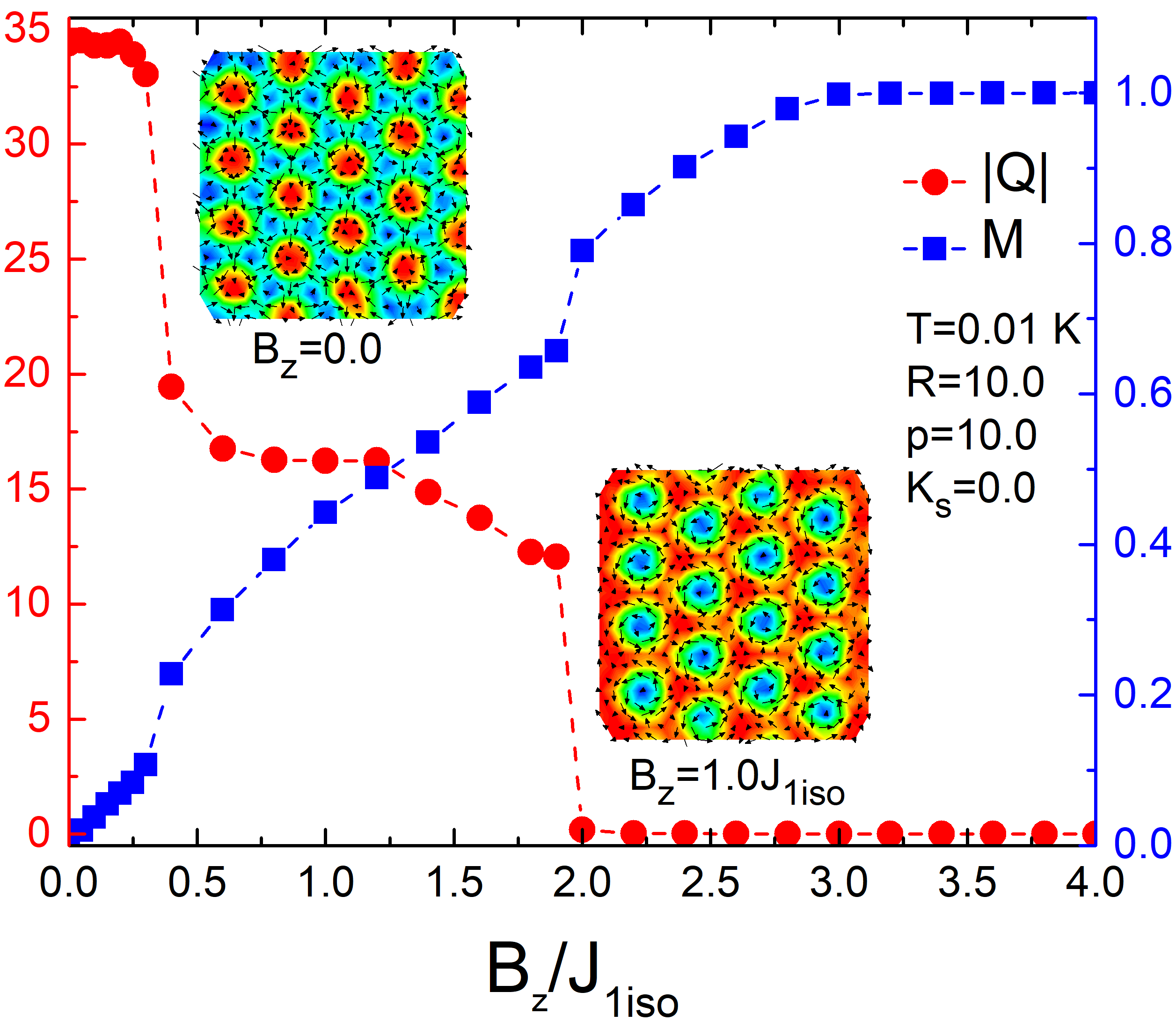}}
	\subfigure[\hspace{0cm}]{\includegraphics[width=0.54\textwidth]{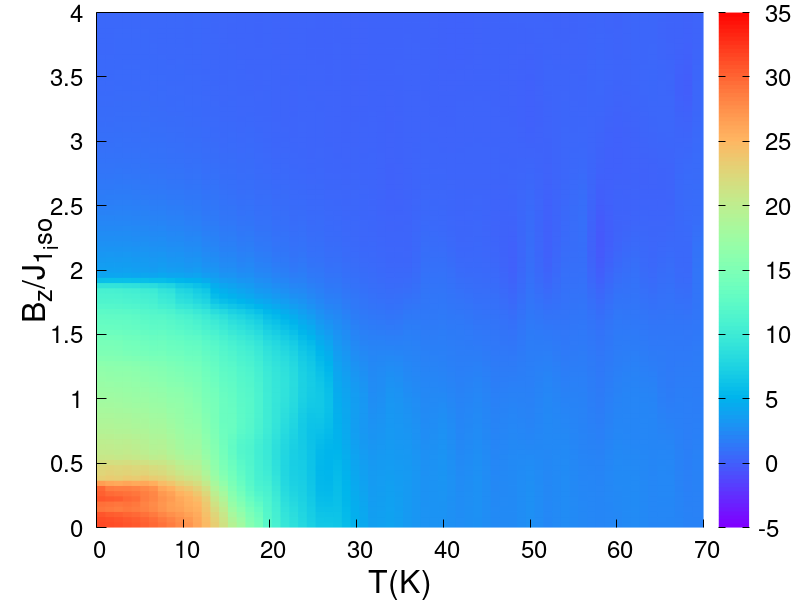}}\\
	\subfigure[\hspace{0cm}]{\includegraphics[width=0.45\textwidth]{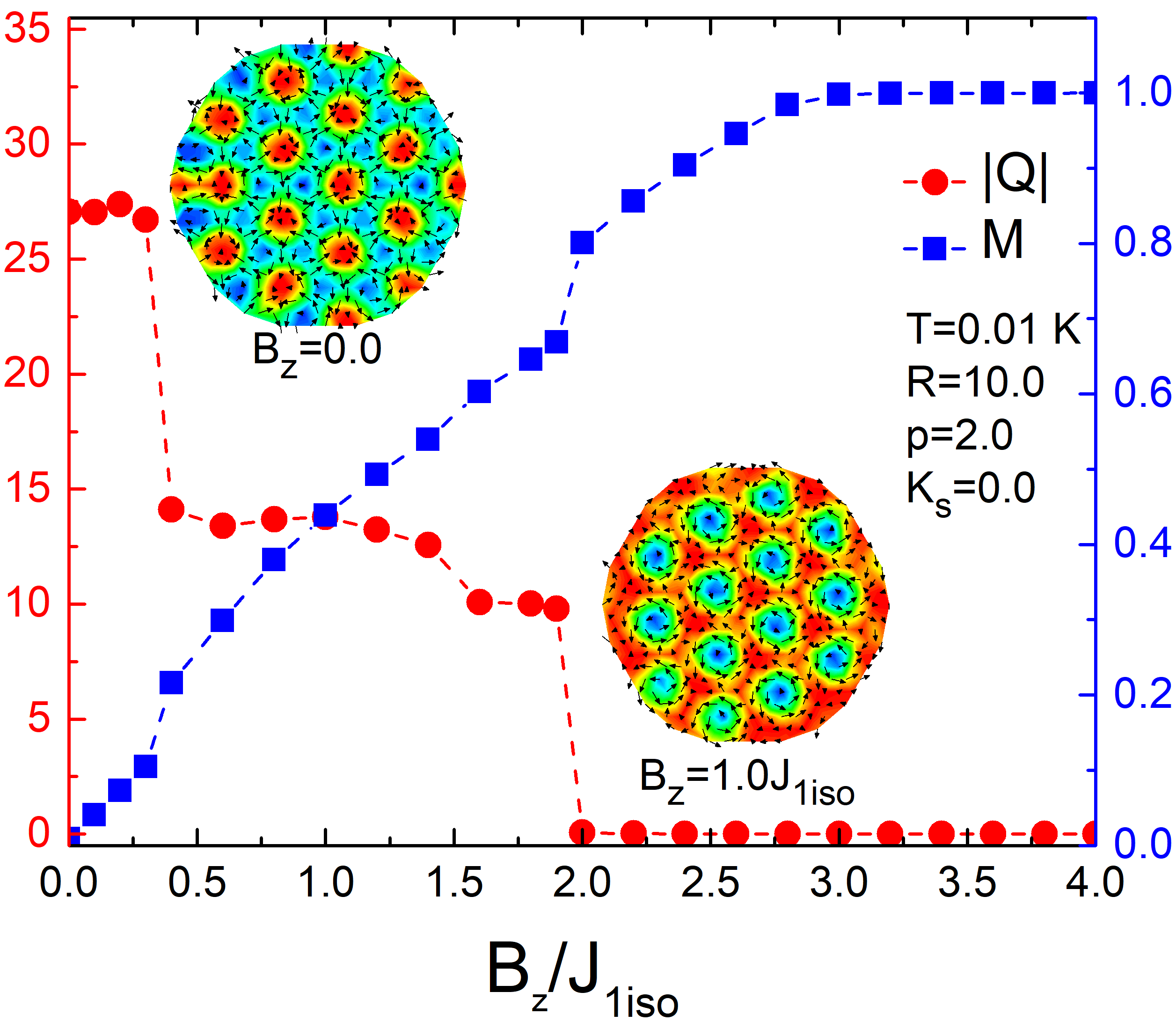}}
	\subfigure[\hspace{0cm}]{\includegraphics[width=0.54\textwidth]{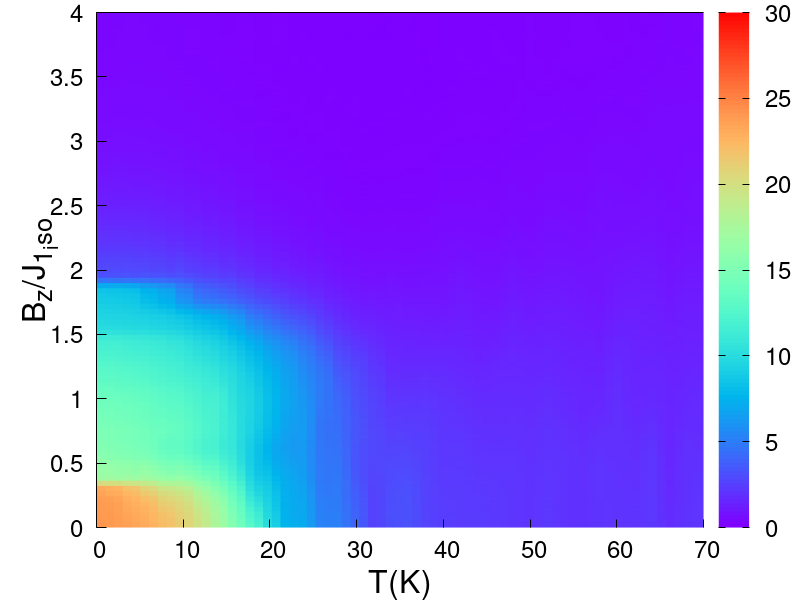}}\\
	\subfigure[\hspace{0cm}]{\includegraphics[width=0.45\textwidth]{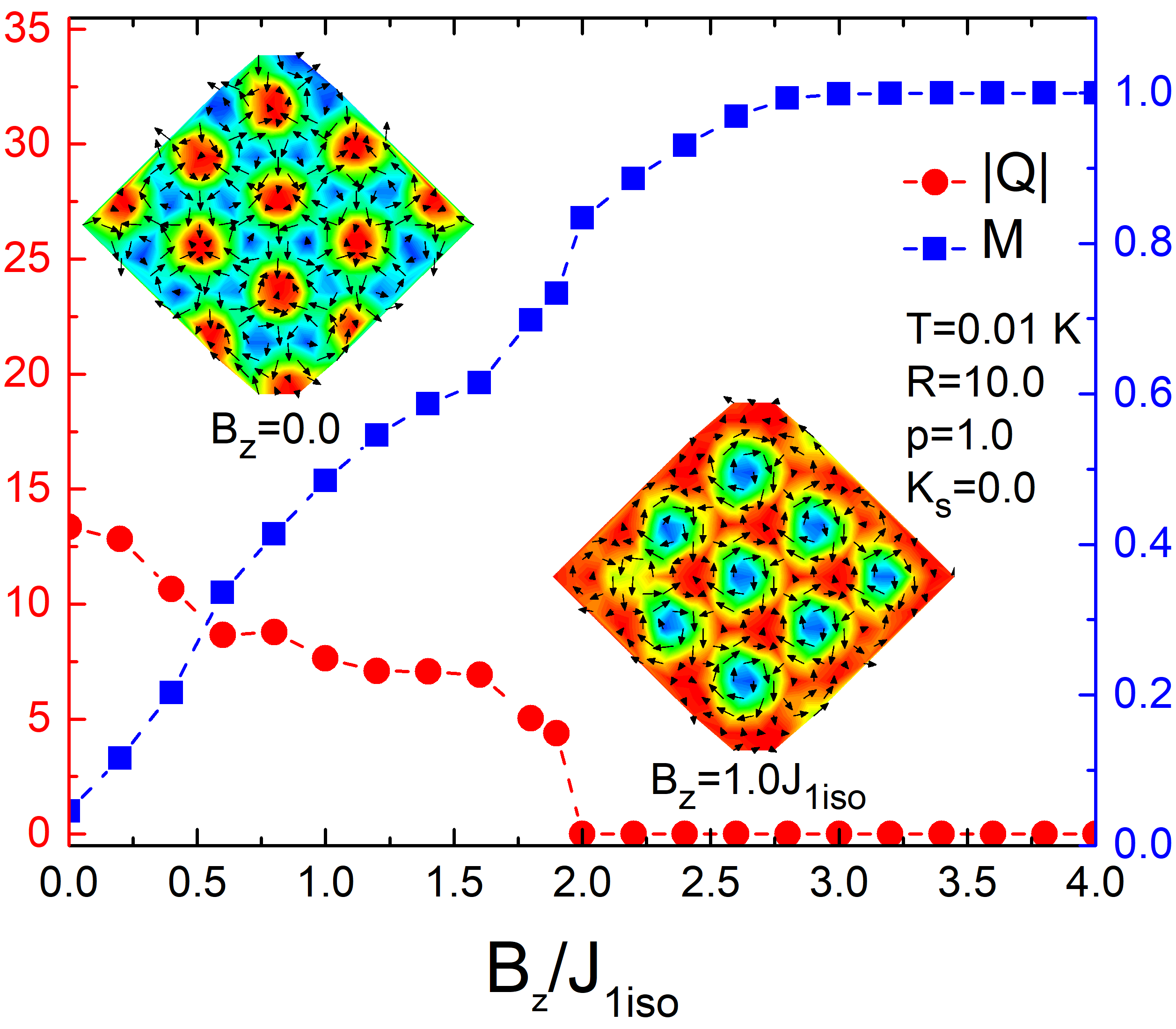}}
	\subfigure[\hspace{0cm}]{\includegraphics[width=0.54\textwidth]{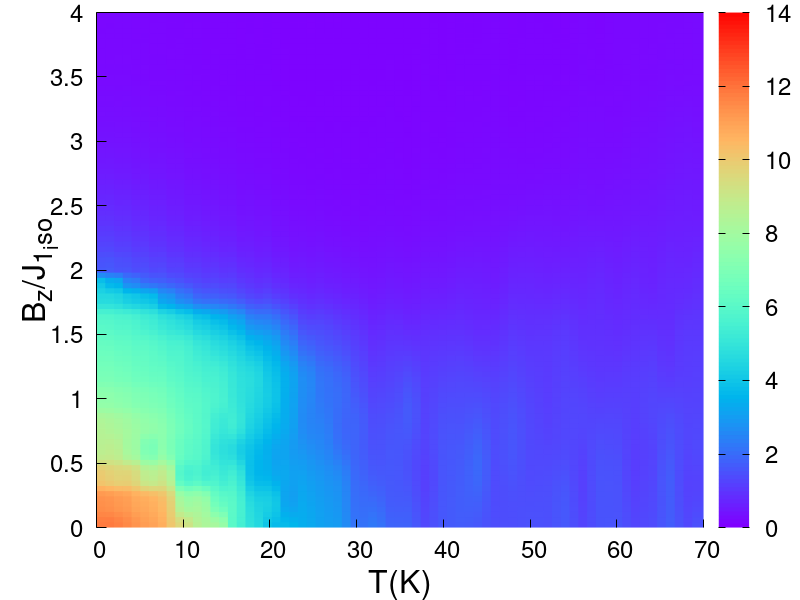}}
	\caption{Left column: Variation of ground state magnetization $M$ and skyrmion number $|Q|$ as functions of the normalized external magnetic field $B_z/J_{1iso}$ for NiI$_2$ nanoflakes with characteristic length $R=10.0$. Right column: color map plot of $|Q|$ in a temperature versus magnetic field plane. The rows from top to bottom correspond to different Minkowski parameters: $p=10.0$ (a, b), $p=2.0$ (c, d), and $p=1.0$ (e, f).}
	\label{fig1}
\end{figure}

First of all, let us treat the model in the absence of magnetic anisotropy acting on the surface spins $(K_{s}=0.0)$.  In Ref. \cite{amoroso}, the magnetic properties of a centrosymmetric $\mathrm{NiI_{2}}$ monolayer were investigated by imposing periodic boundary conditions on the lattice. Unlike some metal halides and Janus monolayers \cite{huang2,liang}, the $\mathrm{NiI_{2}}$ monolayer lacks DMI. Instead, anisotropic symmetric exchange interactions stabilize a spontaneous antibiskyrmion phase even in the absence of an external magnetic field \cite{amoroso}. To systematically investigate how finite size and different boundaries shape the characteristic properties, we simulate the magnetic behavior of modeled $\mathrm{NiI_2}$ nanoflakes. 
In the following discussions, the magnetic properties of $\text{NiI}_2$ nanoflakes with a fixed characteristic length $R=10$ and varying $p$  have been considered. Fig. \ref{fig1} displays the ground state magnetization $M$ and the absolute skyrmion number $|Q|$ as functions of the normalized magnetic field $B_z/J_{1iso}$ (left panels), in addition to the color mapping of the thermal dependence of $|Q|$ over finite temperature region (right panels) for $K_s=0.0$. 
As the Minkowski parameter $p$ decreases through $10.0, 2.0$, and $1.0$, the nanoflake geometry evolves into a square, a disk, and a diamond shape, respectively. This structural modification alters the ratio of surface spins to core spins, directly influencing the confinement of the spin textures (see Fig. \ref{fig_s1} in the Appendix). 

For a square shaped particle at ground state (Fig. \ref{fig1}a), the system exhibits a steep transition from an antibiskyrmion state with topological charge $Q^{*}=2$ at zero field to a skyrmion state with $Q^{*}=1$  as the magnetic field increases. For larger values of the external magnetic field, another transition emerges from a skyrmion state to a field polarized state for which the magnetic moments tend to align with strong external field direction. According to Fig. \ref{fig1}b, antibiskyrmion state survives up to $T \approx 15\text{ K}$
while the field induced skyrmions maintain their stability up to $T \approx 30\text{ K}$.
In Fig. \ref{fig1}(c), we  present the results for a disk shaped nanoflake with $p=2.0$. The reduced spatial area significantly decreases the total number of antibiskyrmions, and skyrmionic vortices tend to stabilize at lower temperatures. However, the modified edge geometry does not alter the critical magnetic field values required for the successive phase transitions.
Fig. \ref{fig1}(e) displays the results for the diamond shaped nanoflake with $p=1.0$ where the sharp transition observed from antibiskyrmion to skyrmion state disappears and becomes a continuous crossover. For $p=1.0$, the flake geometry exhibits sharp corners that physically restrict the formation of complete topological objects, in addition to a higher ratio of surface spins to core spins. Consequently, the boundary induced distortion breaks the collective behavior of the  magnetic frustration around the surface. As a result, the distinct topological phase transition smooths out entirely. Note that the critical field values at which successive ground state transitions occur are barely affected by the edge effects whereas the temperature window that stabilizes topological structures (antibiskyrmions and skyrmions) shrinks. 

\begin{figure}[!h]
	\center
	\includegraphics[width=8.5cm]{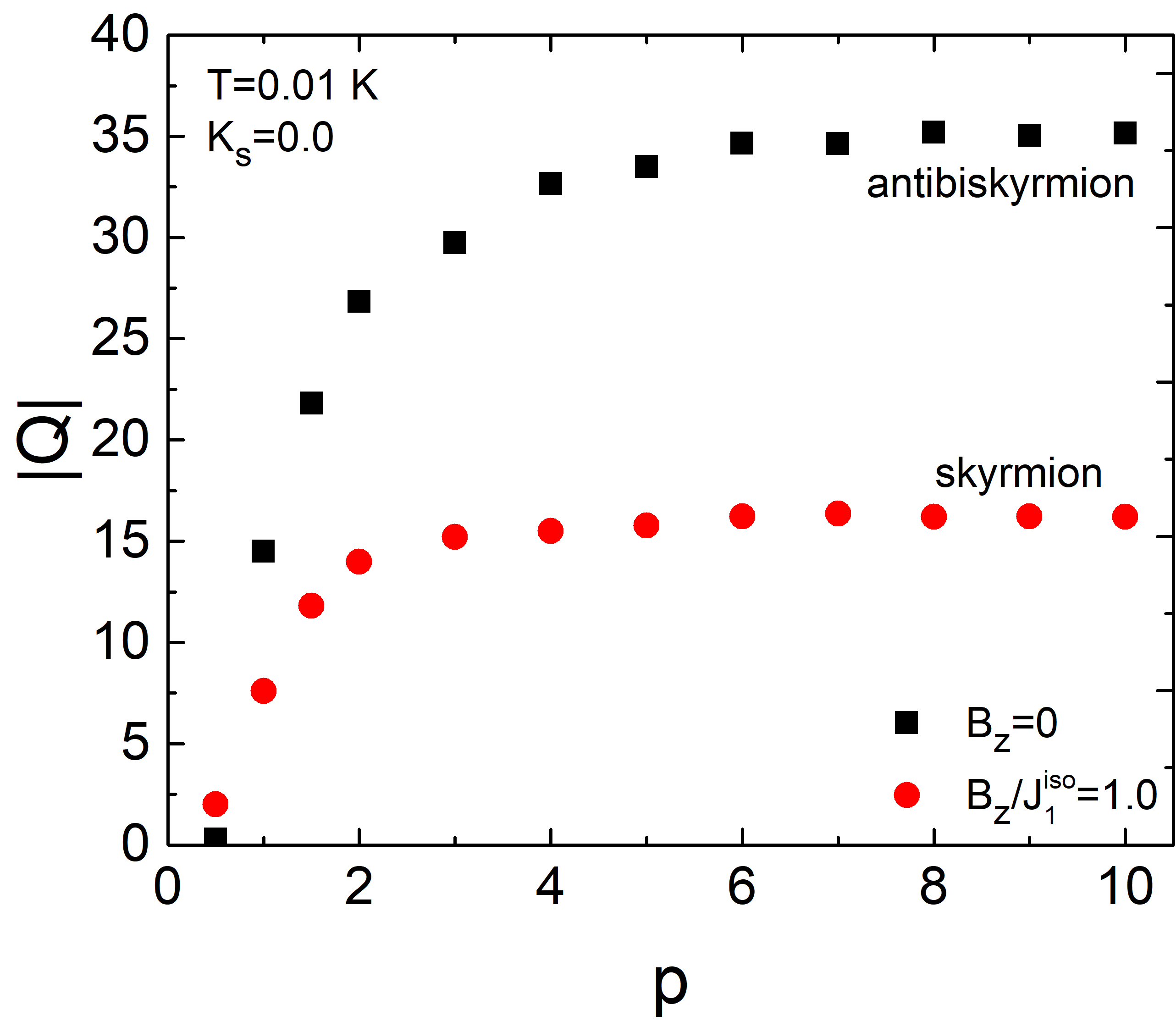}
	\caption{Variation of skyrmion number $|Q|$ as a function of Minkowski parameter $p$ calculated at $T=0.01$ K for a $\mathrm{NiI_{2}}$ nanoflake with $R=10.0$.
		Filled black squares and red circles denote the results in the absence of an external magnetic field ($B_{z}=0$, antibiskyrmion state) and under a normalized external magnetic field ($B_{z}/J_{1iso}=1.0$, skyrmion state), respectively.} \label{fig2}
\end{figure}

Fig. \ref{fig2} demonstrates the effect of the Minkowski parameter $p$ on the absolute skyrmion number $|Q|$ at $T=0.01\text{ K}$.  The variation of $|Q|$ qualitatively follows a similar trend for both the skyrmion and antibiskyrmion phases. As $p$ decreases, the total skyrmion number also exhibits a monotonic decrease. In the zero field regime, skyrmion number of the antibiskyrmion state decreases from a maximum of $|Q| \approx 35$. This corresponds to $\sim 17$ complete vortices in the real space spin configurations. On the other hand, under a moderate magnetic field ($B_z/J_{1iso}=1.0$), we observe a maximum of $|Q| \approx 16$, which corresponds to $\sim 16$ complete vortices in the skyrmion crystal state. These results confirm that the zero field antibiskyrmion and the field driven skyrmion states maintain robust stability across different $p$ values.

\begin{figure}[!h]
	\center
	\subfigure[\hspace{0cm}] {\includegraphics[width=8.0cm]{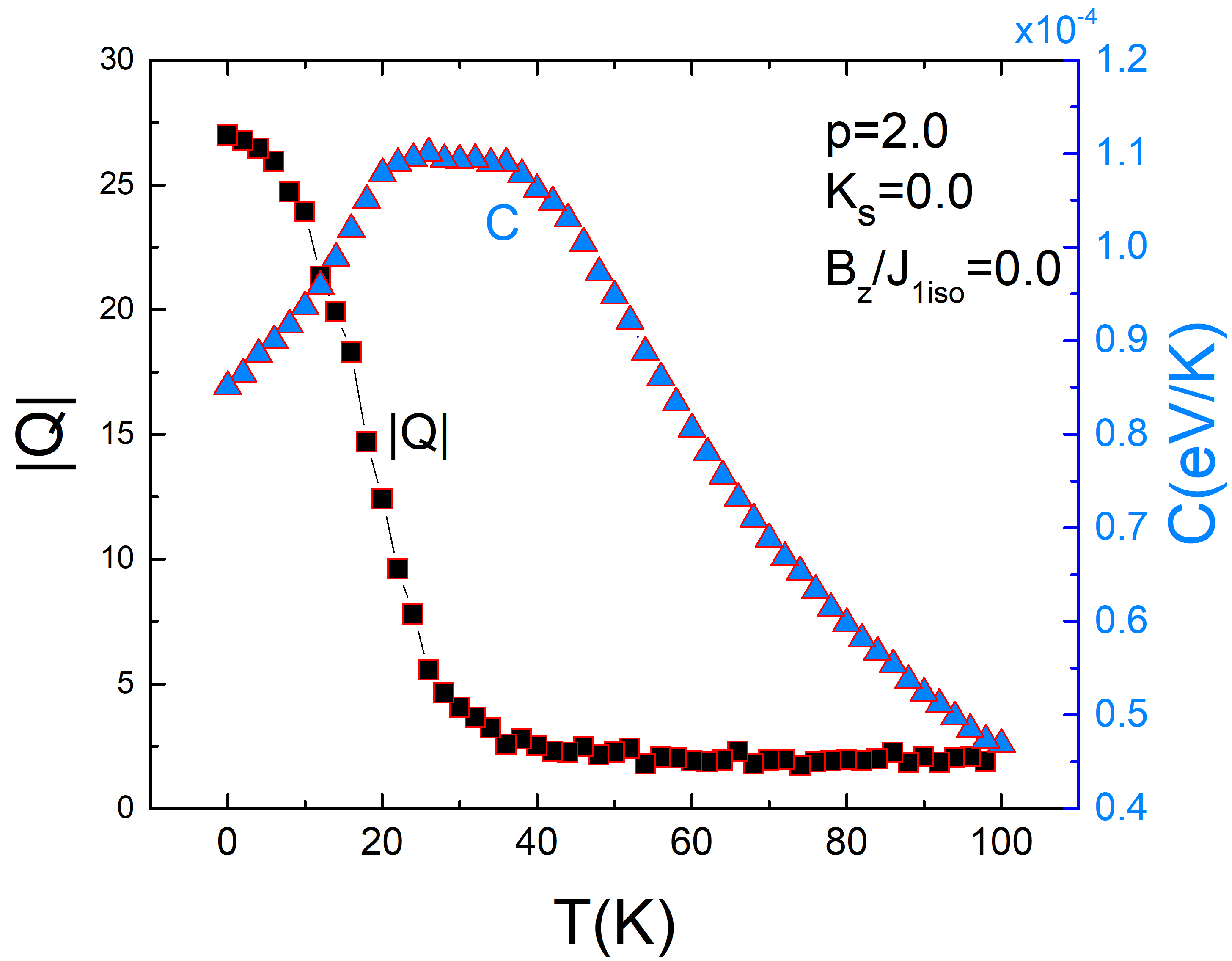}}
	\subfigure[\hspace{0cm}] {\includegraphics[width=8.0cm]{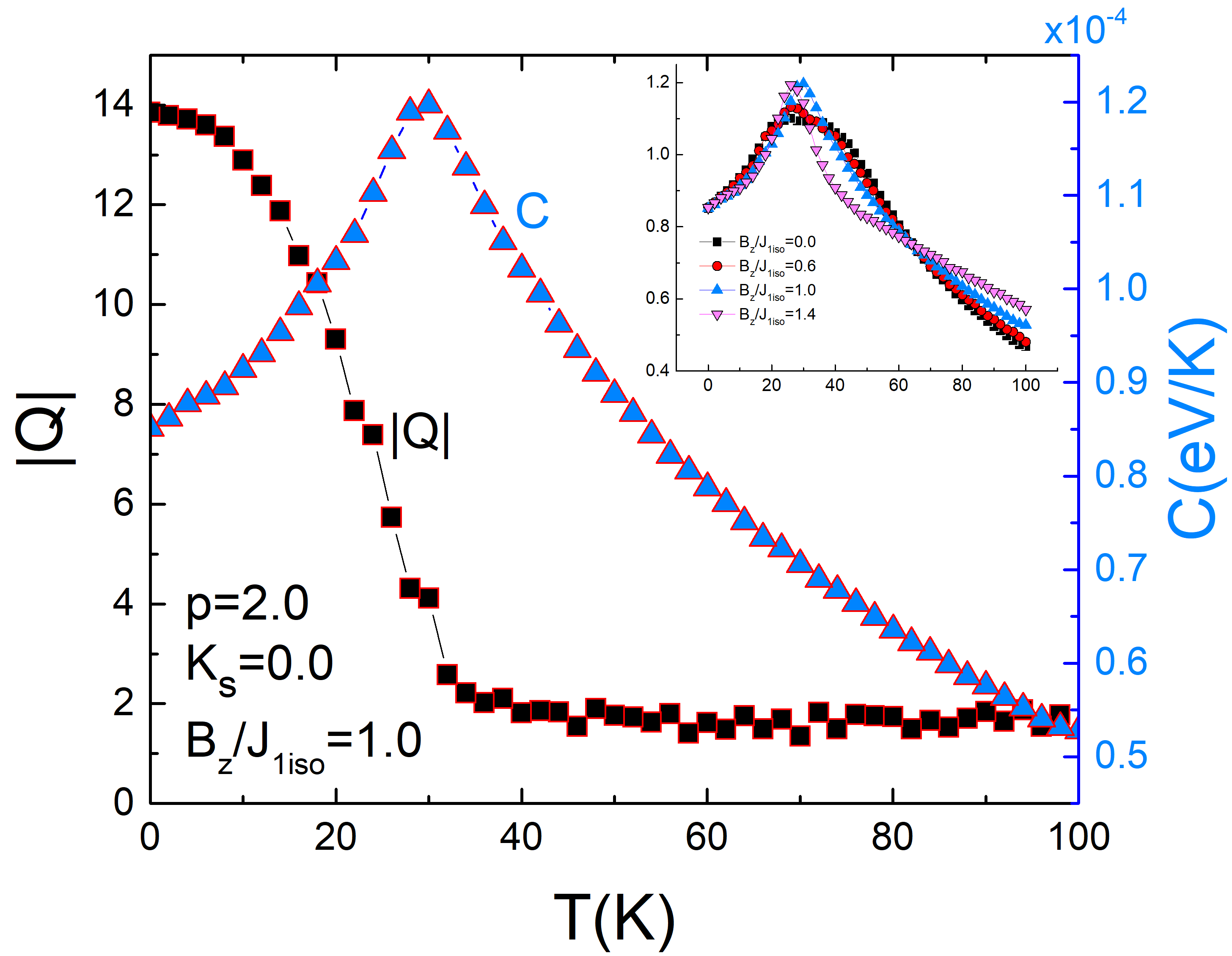}}\\
	\caption{Temperature dependence of absolute skyrmion number $|Q|$ and heat capacity $C$ for a disk shaped nanoflake $(p=2, $R=10$)$ with (a) $B_{z}/J_{1iso}=0.0$ and (b) $B_{z}/J_{1iso}=1.0$. The inset shows the variation $C$ versus $T$ curves as a function of magnetic field.}\label{fig3}
\end{figure}

The temperature and magnetic field dependencies of the absolute skyrmion number and the associated heat capacity can be utilized as an order parameter and response function, respectively to distinguish between skyrmionic and paramagnetic states. As a representative example, Fig. \ref{fig3} shows  the temperature dependence of $|Q|$ and heat capacity $C$ for the disk geometry $(p=2.0)$. In the absence of an external magnetic field at $B_z/J_{1iso} = 0.0$, the heat capacity $C$ exhibits a broad Schottky type rounded cusp. 
Contrarily, under a normalized magnetic field of $B_z/J_{1iso} = 1.0$,  the external field stabilizes the skyrmion lattice at low temperatures.  As the temperature rises, increasing thermal fluctuations overcome this stabilization. This thermal energy causes a collective melting of the topologically protected skyrmion lattice and a sharp peak emerges in $C$ near $T \approx 30\text{ K}$, indicating a clear phase transition.
We have carefully investigated the physical origin of the aforementioned Schottky anomaly through extensive simulations and we concluded that the peak does not diverge with varying characteristic length $R$ and the Minkowski parameter $p$. The broad cusp originates directly from the intrinsic magnetic frustration of the lattice rather than finite size effects.  Instead, increasing the external magnetic field strength considerably sharpens the heat capacity peak (for instance, see the inset in Fig. \ref{fig3}b).

\subsection{Skyrmion and antibiskyrmion formation under surface anisotropy }
\begin{figure}[!h]
	\center
	\subfigure[\hspace{0cm}] {\includegraphics[width=7.2cm]{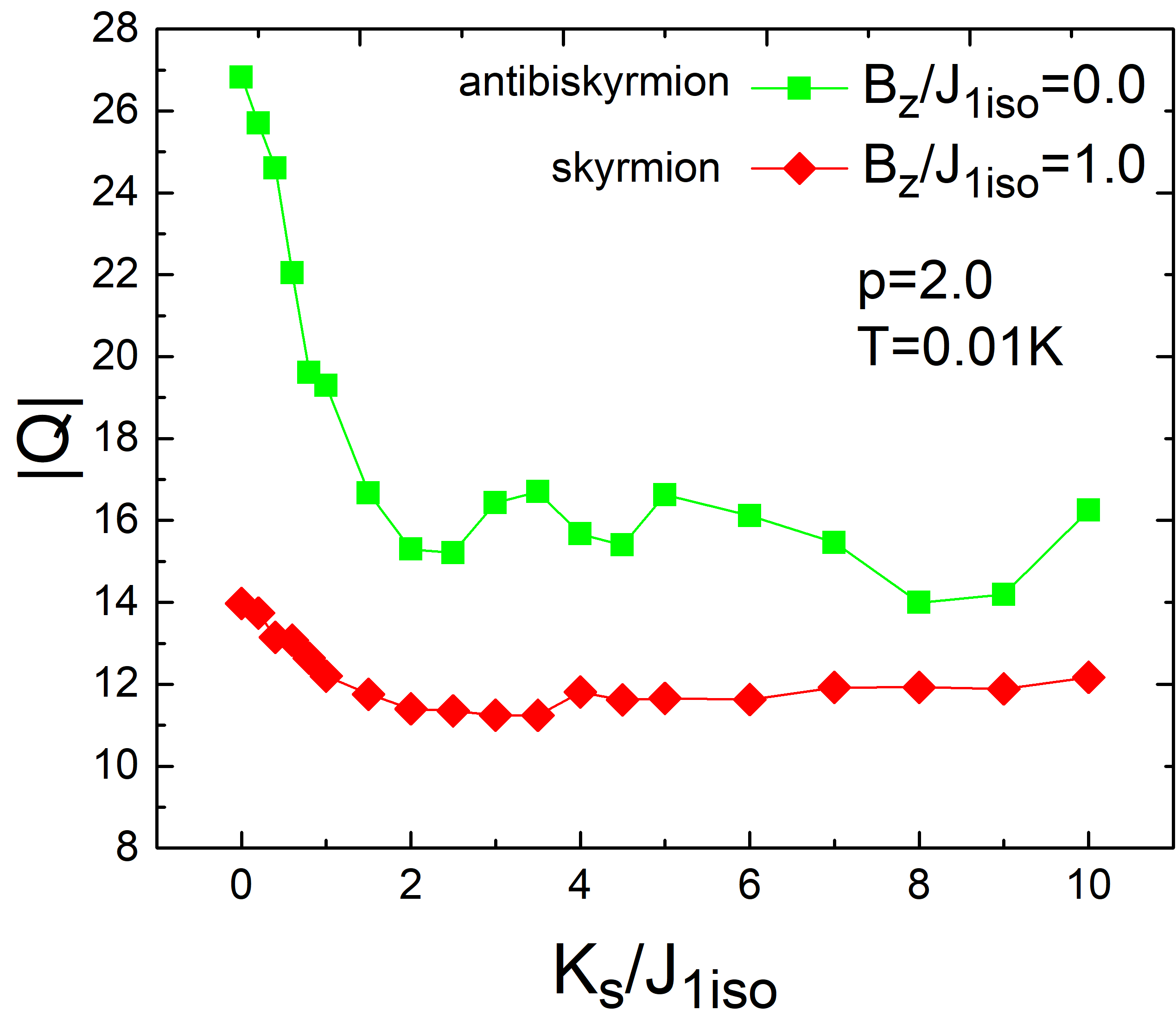}}
	\subfigure[\hspace{0cm}] {\includegraphics[width=8.0cm]{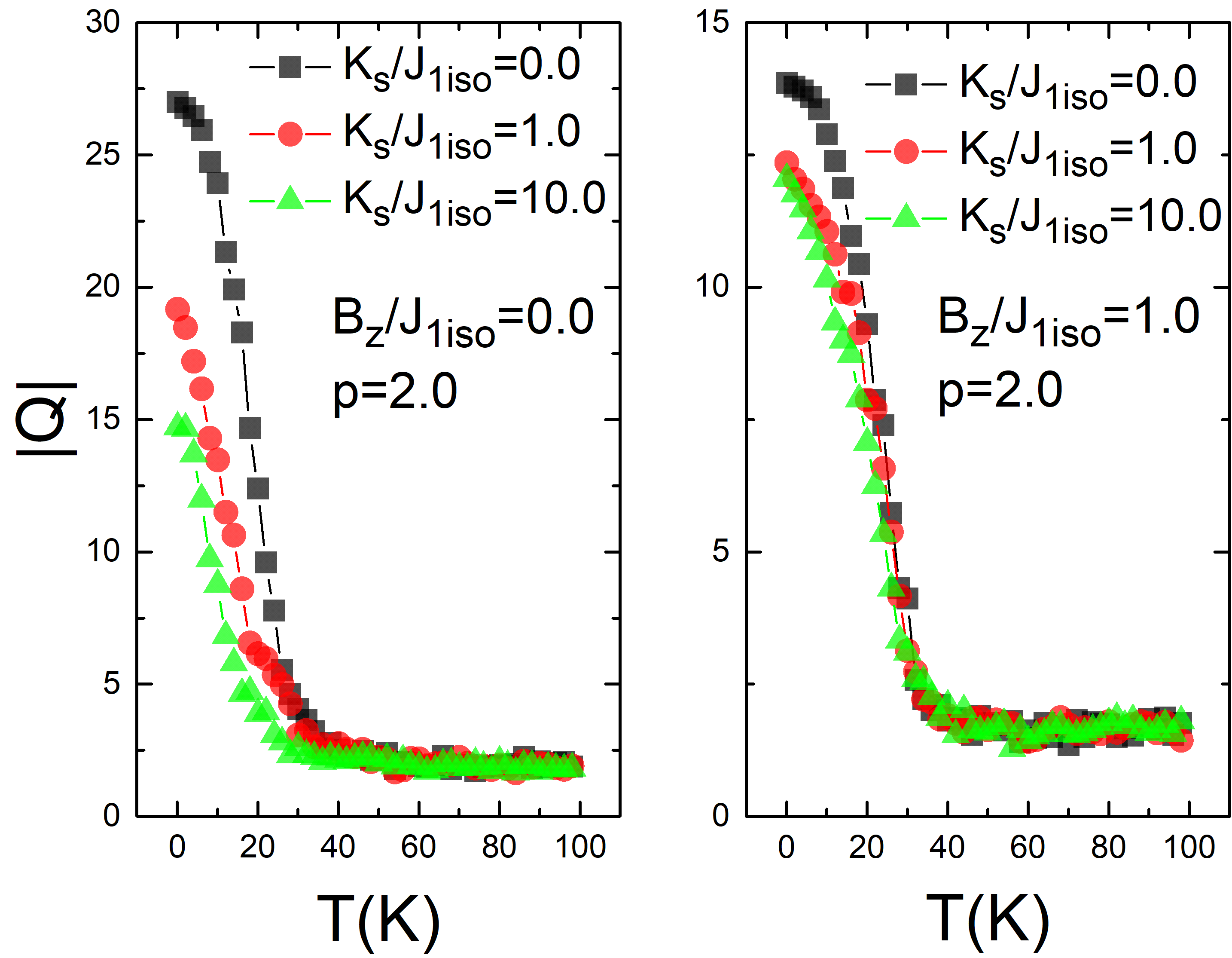}}\\
	\caption{(a) Variation of absolute skyrmion number $|Q|$ as a function of normalized surface anisotropy  $K_{s}/J_{1iso}$ for a disk-shaped nanoflake $(p=2, R=10)$ calculated at $T=0.01$ K. (b) Finite temperature behavior of $|Q|$ under $B_{z}/J_{1iso}=0.0$ (left) and $1.0$ (right).}\label{fig4}
\end{figure}

In the preceding discussions, we have focused on systems with zero surface anisotropy ($K_s = 0.0$). In the remainder of the work, we investigate how a finite surface anisotropy modifies the formation and stability of the topological states. According to our simulation results, the surface effects become prominent for $p\lesssim 2.0$ (see Fig. \ref{fig2}). Hence in the present analysis, we focus our attention on the $\mathrm{NiI_{2}}$ nanoflakes with the disk geometry ($p=2.0$) and characteristic length $R=10$. Fig. \ref{fig4}(a) shows  the variation of the absolute skyrmion number $|Q|$ as a function of the normalized surface anisotropy $K_s/J_{1iso}$ at $T=0.01\text{ K}$.  As $K_s$ increases, $|Q|$ exhibits a sudden drop  for both the zero field antibiskyrmion state and the field driven skyrmion state. At higher $K_s$ values, the topological charge reaches a saturation level. In this case, the strong surface anisotropy forces the boundary spins to align directly with the anisotropy axis, causing the surface spins to detach from the inner  collective topological texture. This physical dissociation reduces the total number of complete vortices. Influence of the surface anisotropy in the finite temperature region is depicted in Fig. \ref{fig4}b where it can be clearly seen that $|Q|$ exhibits a gradual decrease with increasing $K_{s}$ below the transition temperature for both zero field and field stabilized phases. It is worth mentioning that in the zero field regime ($B_z/J_{1iso} = 0.0$), an increase in surface anisotropy reduces the thermal stability of the antibiskyrmion phase and the critical temperature decreases at higher $K_s$ values. Conversely, under a moderate magnetic field ($B_z/J_{1iso} = 1.0$), the transition temperature remains constant near $T \approx 30\text{ K}$ for the whole $K_s$ range. This latter result shows that the external magnetic field protects the thermal robustness of the skyrmion state against surface modifications.

\begin{figure}[!h]
	\center
	\subfigure[\hspace{0cm}] {\includegraphics[width=8.0cm]{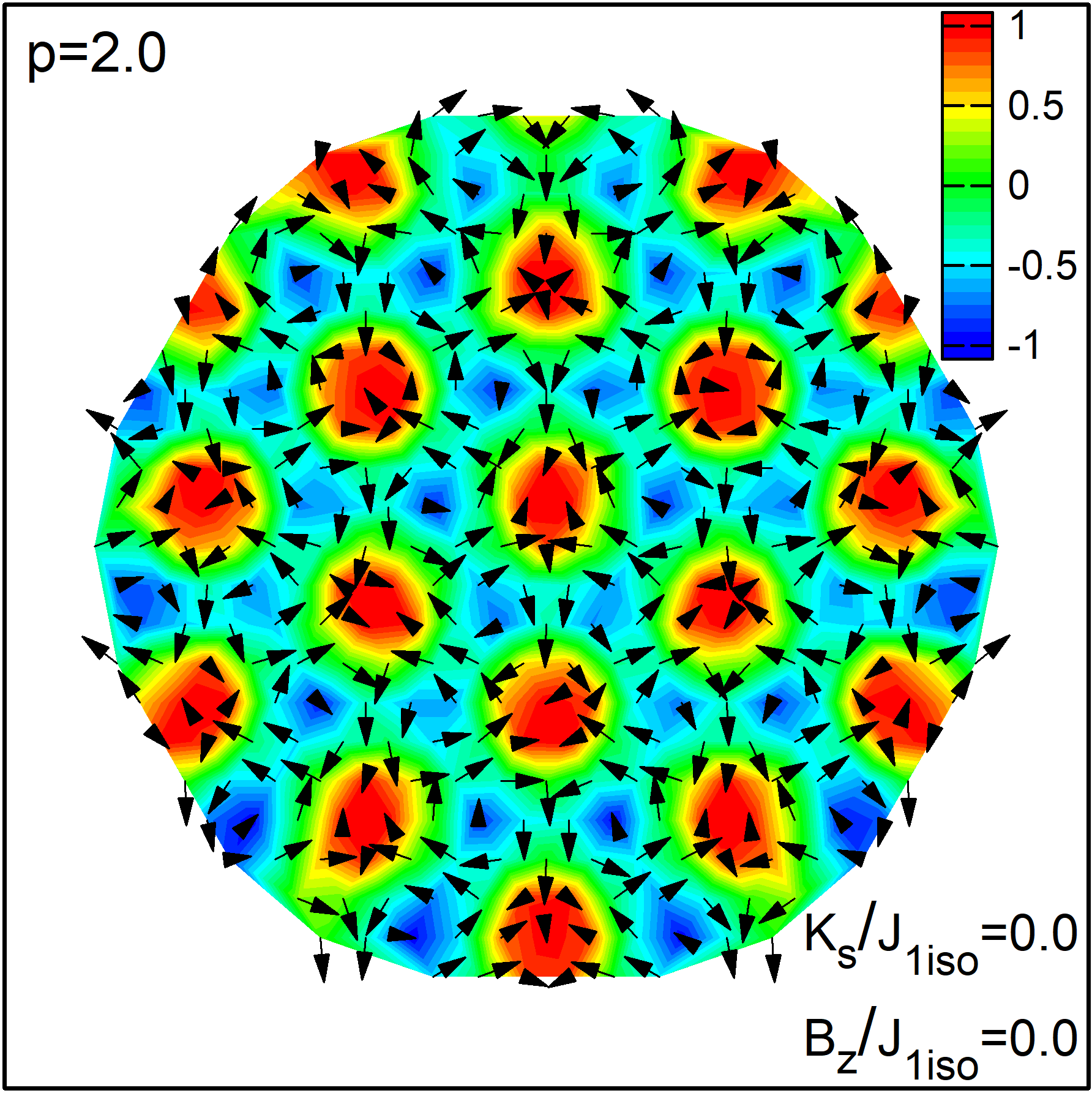}}
	\subfigure[\hspace{0cm}] {\includegraphics[width=8.0cm]{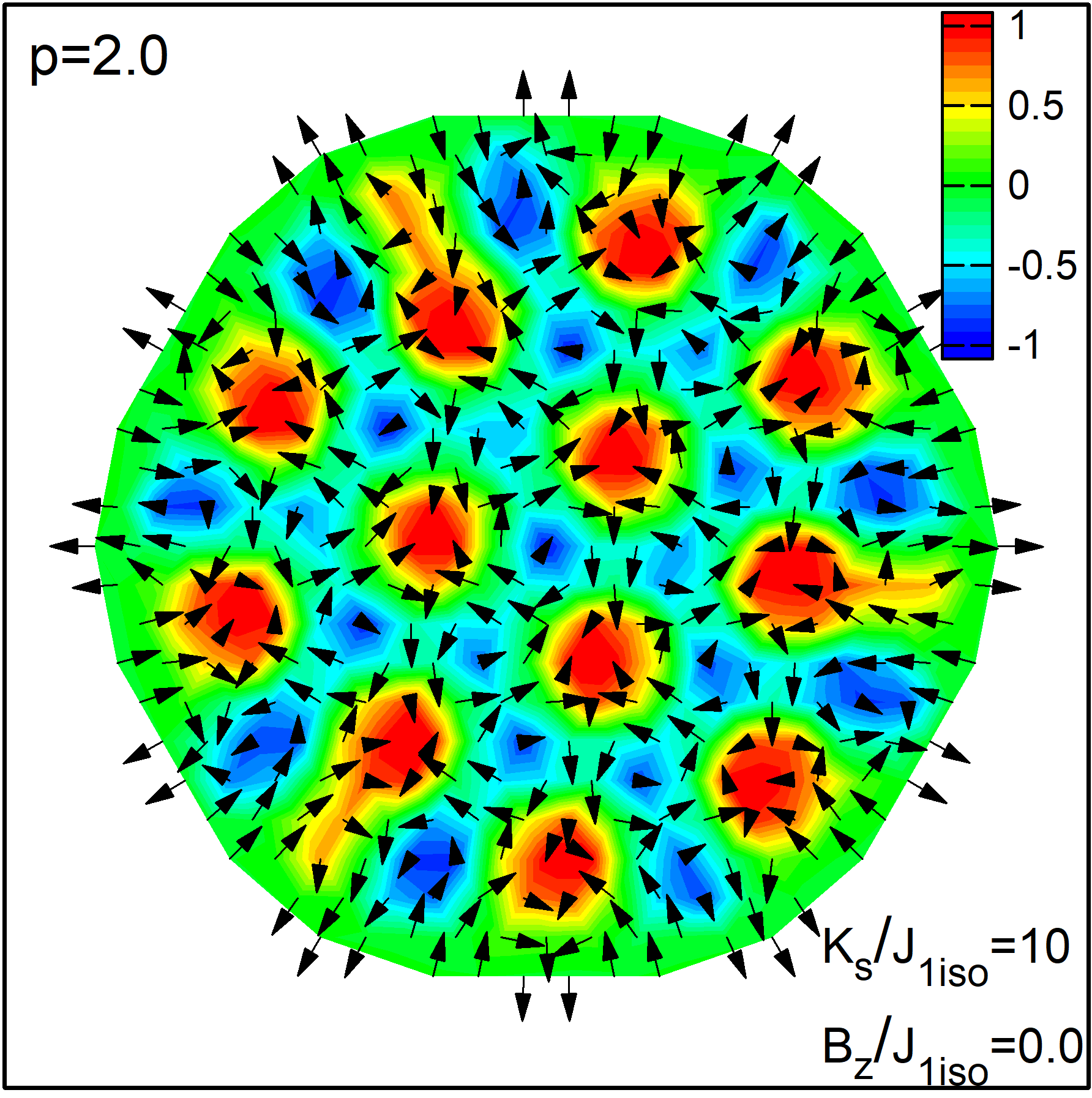}}\\
	\subfigure[\hspace{0cm}] {\includegraphics[width=8.0cm]{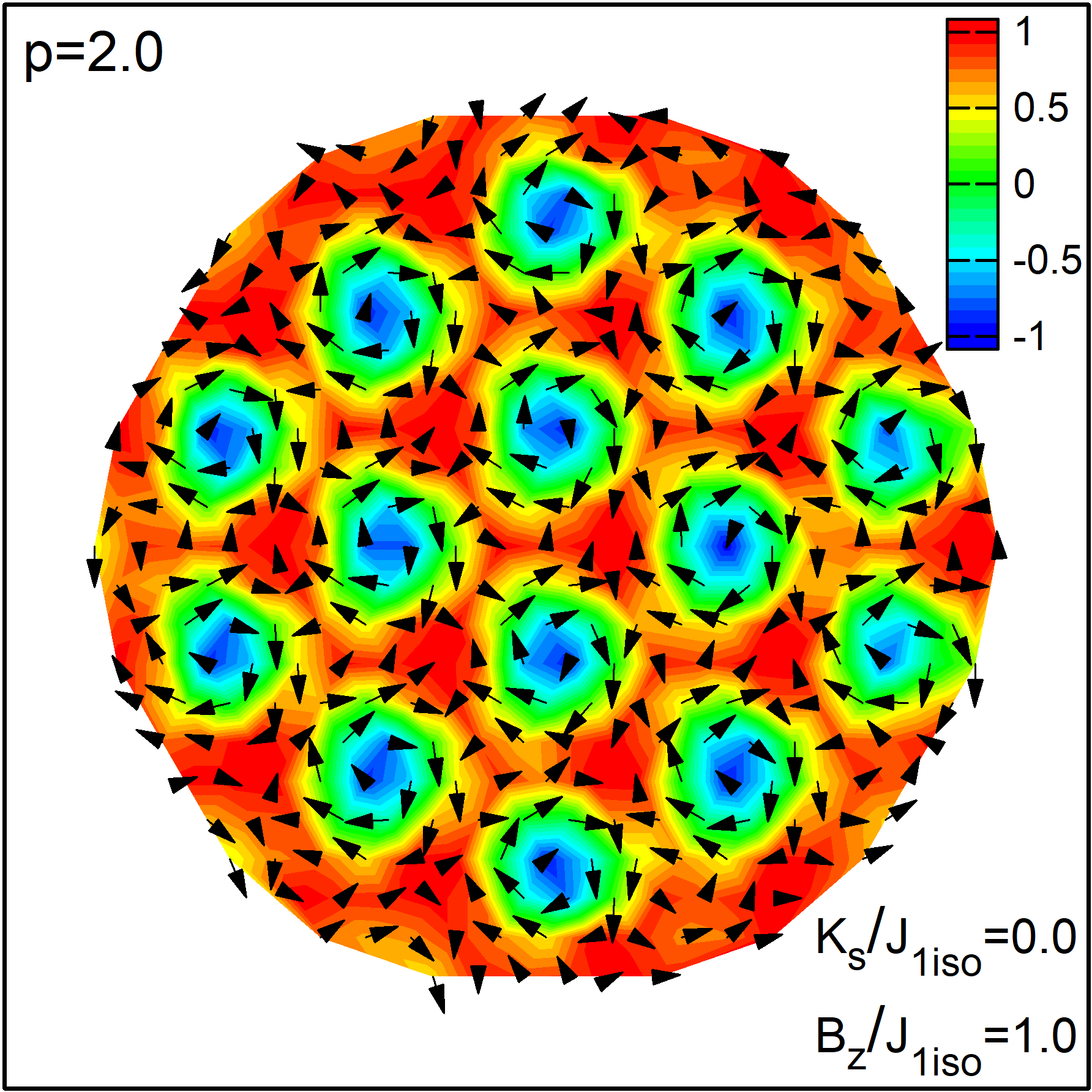}}
\subfigure[\hspace{0cm}] {\includegraphics[width=8.0cm]{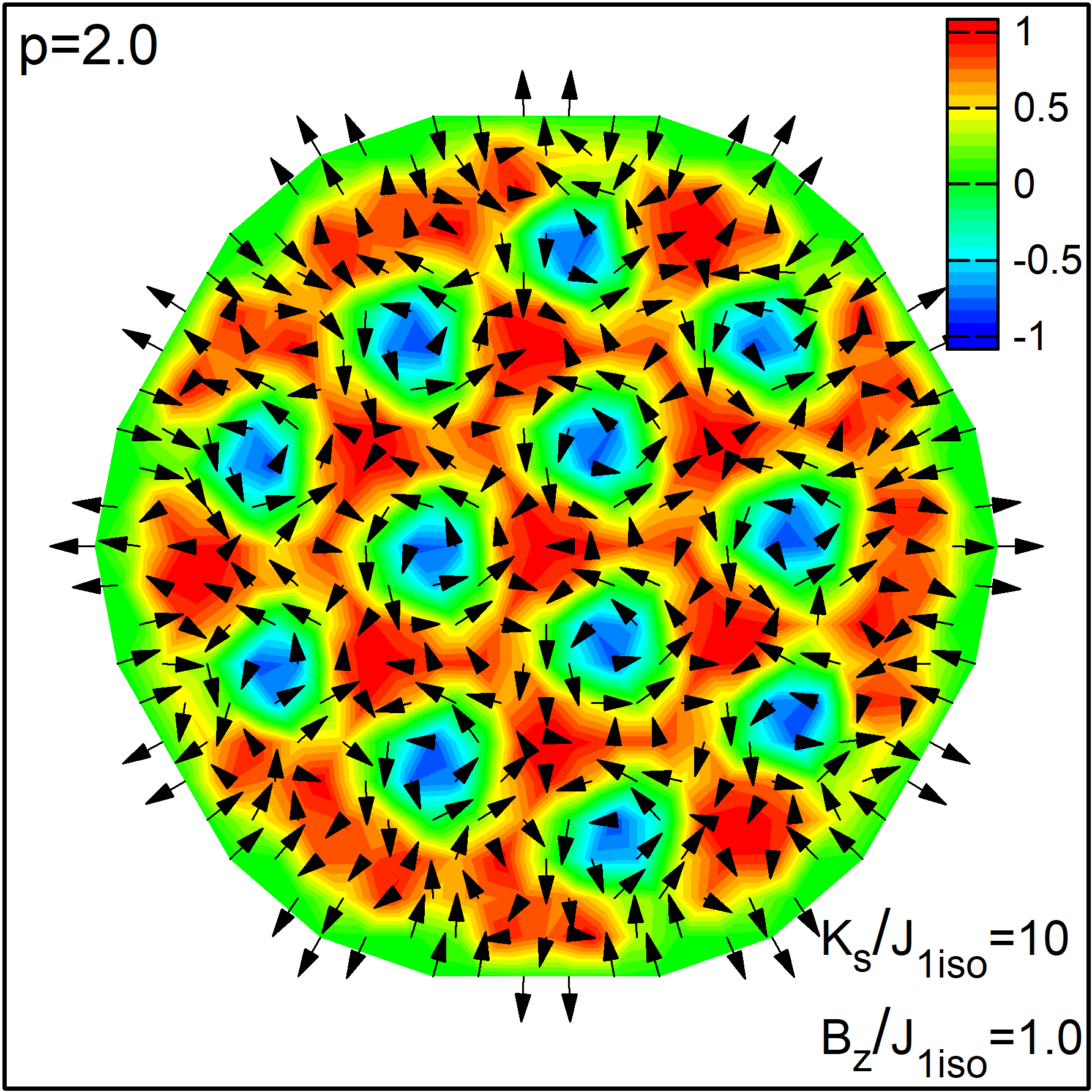}}\\
	\caption{Real space spin configurations of a disk-shaped nanoflake $(p=2, R=10)$ calculated at $T=0.01$ K with some selected model parameters: (a) $K_s/J_{1iso}=0.0, B_z/J_{1iso}=0.0$, (b) $K_s/J_{1iso}=10.0, B_z/J_{1iso}=0.0$, (c) $K_s/J_{1iso}=0.0, B_z/J_{1iso}=1.0$, and (d) $K_s/J_{1iso}=10.0, B_z/J_{1iso}=1.0$. The color map represents the out-of-plane spin component $S_z$.}\label{fig5}
\end{figure}

The spatial orientation of the surface spins with or without the surface magnetic anisotropy have been illustrated in Fig. \ref{fig5}. The lattice parameter for a monolayer $\mathrm{NiI_{2}}$ is reported to be 3.96 $\AA$ corresponding to a diameter of approximately $1.6\text{ nm}$ for both skyrmion and antibiskyrmion particles \cite{amoroso}. As a notable observation, the presence of surface anisotropy and edge effects do not have any significant impact on the vortex size. The reason may be due to the fact that the physical dimensions of the topological objects
is governed by the magnetic frustration between isotropic exchange interactions, specifically $J_{1iso}$ and $J_{3iso}$ \cite{amoroso}. A direct comparison of Fig. \ref{fig5}a with Fig. \ref{fig5}b for antibiskyrmions, as well as Fig. \ref{fig5}c and Fig. \ref{fig5}d for skyrmions confirms that  $K_s$ solely governs the orientation of the localized spins at the boundaries of the nanoflake.

\section{Conclusion}\label{conclude}
We investigated the magnetic properties and skyrmion survival mechanisms in a centrosymmetric $\mathrm{NiI_{2}}$ monolayer nanoflake. We controlled surface effects through atomistic edge engineering using the Minkowski parameter $p$ and by tuning the magnetic surface anisotropy. As suggested by Amoroso et al. \cite{amoroso},  successive ground state phase transitions emerge in the system,  respectively taking place from antibiskyrmion to skyrmion and skyrmion to field polarized phases with increasing field. We demonstrate that these transitions occur independently of the particle shape for $p$ ranging from $p=1.0$ (diamond)  to $p=2.0$ (disk) and finally to $p=10.0$ (square).

In the first part of the work, finite size effects have been handled for the limiting case of  zero surface anisotropy. According to our results, the modified edge geometry mimicked by varying $p$ does not alter the critical magnetic field values required for the successive ground state phase transitions. As $p$ value decreases, the surface to total spin ratio increases, and surface spins govern the magnetic behavior of the system, leading to a decline in the total skyrmion number. For sufficiently small $p$, such as $p=1.0$, the flake geometry exhibits sharp corners that physically restrict the formation of complete topological objects, and the boundary-induced distortion breaks the collective behavior of the magnetic frustration around the surface. As a result, the distinct topological phase transition smooths out entirely. Our results show that the edge effects also shrink the temperature window that stabilizes topological structures such as antibiskyrmions and skyrmions. These results confirm that the zero field antibiskyrmion and the field driven skyrmion states maintain robust stability across different $p$ values.

In the second part, we analyzed the case with nonzero surface anisotropy ($K_{s}\neq0$). Strong surface anisotropy produces a pinning effect that forces the boundary spins to align directly with the anisotropy axis. This alignment detaches the surface spins from the inner collective topological texture. The resulting physical dissociation reduces the total number of complete vortices. In the zero field regime, increasing surface anisotropy reduces the thermal stability of the antibiskyrmion phase and lowers the critical temperature. Conversely, under a moderate magnetic field, the transition temperature is found to remain constant near $T \approx 30 K$ for the whole $K_s$ range. This latter result demonstrates that the external magnetic field preserves the thermal stability of the skyrmion state against surface-induced perturbations.
Last, but not least, we have demonstrated that the presence of surface anisotropy and edge effects do not have any significant impact on the vortex size. This final observation may be attributed to the fact that the characteristic size of the topological objects is primarily governed by the magnetic frustration arising from the competing isotropic exchange interactions, particularly $J_{1\mathrm{iso}}$ and $J_{3\mathrm{iso}}$.

Overall, the present results offer further insight into the interplay between finite-size effects, edge engineering, and external magnetic fields in frustrated magnetic nanoparticles. We anticipate that these findings will serve as a valuable theoretical reference for future experimental studies and stimulate further research on topological spin textures in low-dimensional magnetic systems.

\newpage
\section*{Appendix: Morphological Properties and  Exchange Tensors for $\mathrm{NiI_{2}}$ nanoflake}\label{append}
\begin{figure}[!h]
	\center
	\includegraphics[width=9.5cm]{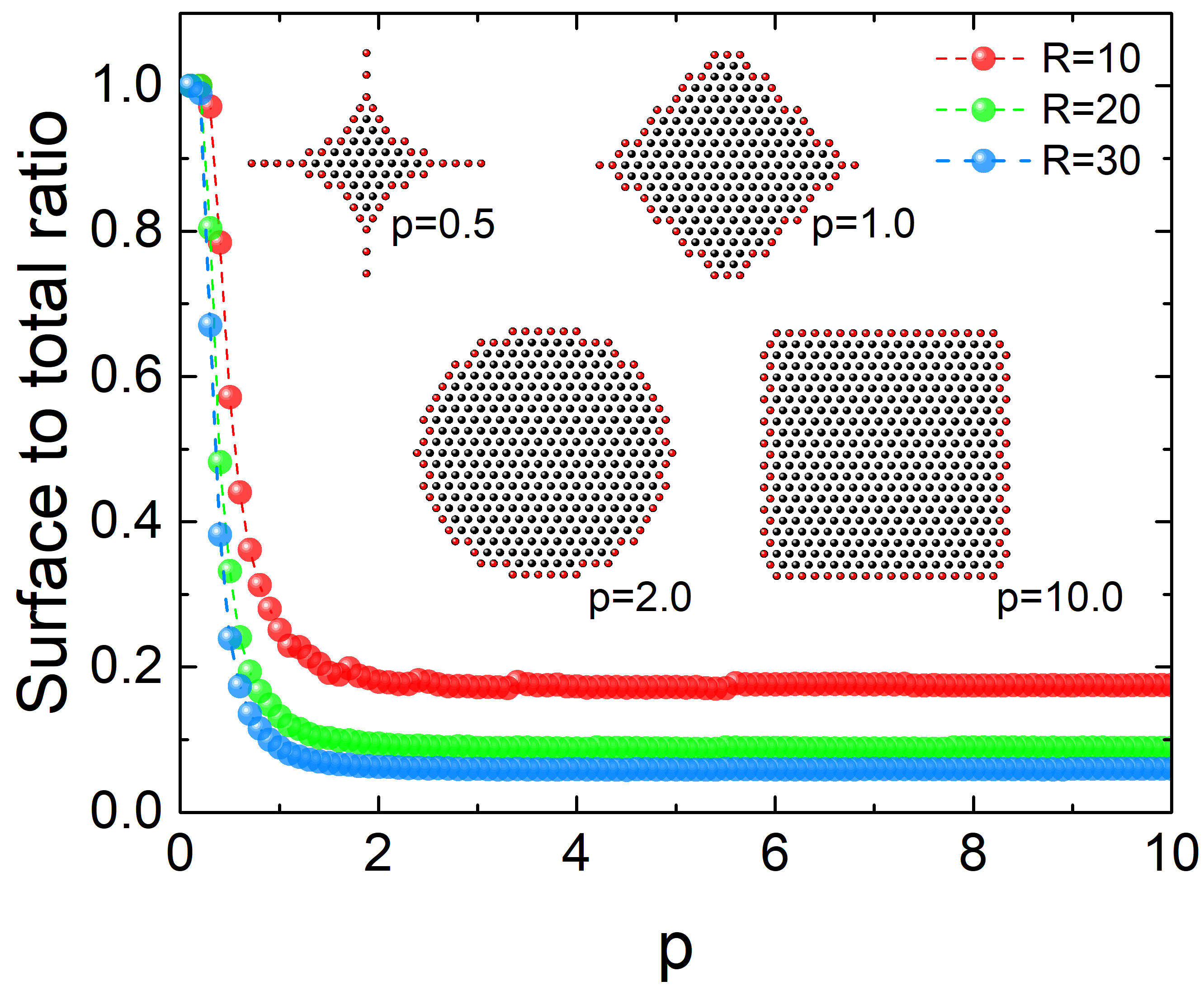}
	\caption{Ratio of surface spins  to total spins as a function of Minkowski parameter $p$ of the modeled $\mathrm{NiI_{2}}$ nanoflakes. Different curves correspond to different characteristic lengths $R$. Insets show the geometric evolution of the nanoflakes for selected $p$ values. Note that the surface (inner) spins are denoted by filled red (black) circles. } \label{fig_s1}
\end{figure}

\begin{itemize}
	\item 
	Nearest-neighbor exchange tensor for pristine $\mathrm{NiI_{2}}$ monolayer:
	\begin{equation*}
		\resizebox{\textwidth}{!}{$
			\mathbf{J}_{01}^{1NN} =
			\begin{bmatrix}
				-0.00800 & 0.0 & 0.0 \\
				0.0 &  -0.00560 & -0.00140 \\
				0.0 & -0.00140 &  -0.00730
			\end{bmatrix},
			\quad
			\mathbf{J}_{02}^{1NN} =
			\begin{bmatrix}
				-0.00620 &  -0.00104 & -0.00121 \\
				 -0.00104 &  -0.00740 &  0.00070 \\
				-0.00121  & 0.00070 &  -0.00730
			\end{bmatrix},
			\quad
			\mathbf{J}_{03}^{1NN} =
			\begin{bmatrix}
				 -0.00620 & 0.00104  &  0.00121 \\
				0.00144 & -0.00740  &  0.00070 \\
				0.00121 &  0.00070 & -0.00730
			\end{bmatrix}
			$}
	\end{equation*}
	
		\begin{equation*}
		\resizebox{\textwidth}{!}{$
			\mathbf{J}_{04}^{1NN} =
			\begin{bmatrix}
				-0.00800 & 0.0 & 0.0 \\
				0.0 &  -0.00560 & -0.00140 \\
				0.0 & -0.00140 &  -0.00730
			\end{bmatrix},
			\quad
			\mathbf{J}_{05}^{1NN} =
			\begin{bmatrix}
				-0.00620 &  -0.00104 & -0.00121 \\
				-0.00104 &  -0.00740 &  0.00070 \\
				-0.00121  & 0.00070 &  -0.00730
			\end{bmatrix},
			\quad
			\mathbf{J}_{06}^{1NN} =
			\begin{bmatrix}
	-0.00620 & 0.00104  &  0.00121 \\
	0.00144 & -0.00740  &  0.00070 \\
	0.00121 &  0.00070 & -0.00730
\end{bmatrix}
			$}
	\end{equation*}
	\end{itemize}
Note that we construct these tensor forms by adding the isotropic exchange constant $J_{1iso}$ directly to the diagonal elements of the two-site anisotropy tensor provided by Amoroso et al. \cite{amoroso}. We also express all matrix elements in units of eV.

\begin{figure}[!h]
	\center
	\includegraphics[width=13.0cm]{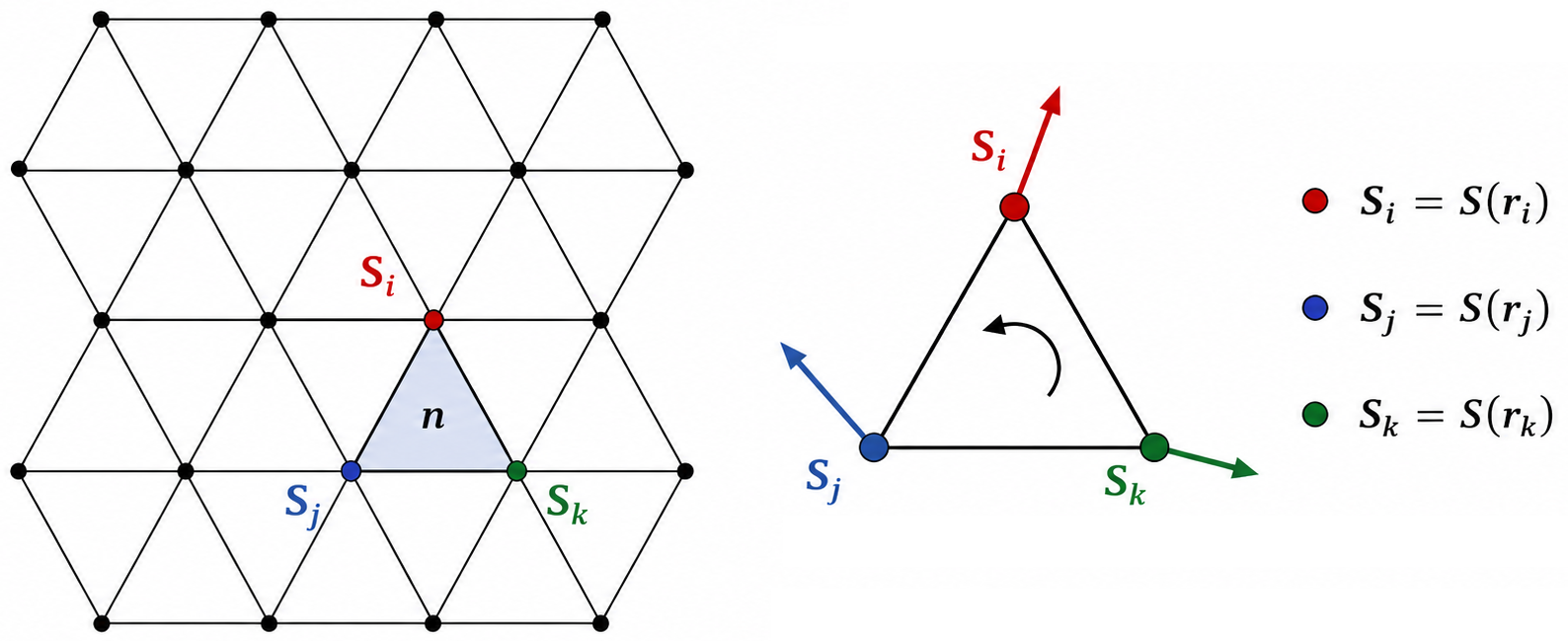}
	\caption{Equilateral triangular lattice used in Eq. (\ref{eq6}) to calculate the skyrmion number $Q$. The spin vectors $\mathbf{s}_{i}$, $\mathbf{s}_{j}$, and $\mathbf{s}_{k}$ define the spins at the vertices of the $n$th triangle. Note that these vertices follow a counterclockwise order.} \label{fig_s2}
\end{figure}

\section*{Acknowledgements}	
The computational resources are provided by TUBITAK ULAKBIM, High Performance 
and Grid Computing Center (TR-Grid e-Infrastructure). 
		
		
		
		\newpage
		\bibliographystyle{elsarticle-num} 
		\bibliography{references}
		
		
		
	\end{document}